\pdfoutput=1
\documentclass{article}

\usepackage{arxiv}

\usepackage[utf8]{inputenc}
\usepackage[T1]{fontenc}
\usepackage{amsmath,amssymb,amsthm}
\usepackage{graphicx}
\usepackage{booktabs}
\usepackage{array}
\usepackage{microtype}
\usepackage[numbers,sort&compress]{natbib}
\usepackage{url}
\usepackage[hidelinks]{hyperref}

\newtheorem{proposition}{Proposition}
\newtheorem{lemma}{Lemma}
\newtheorem{theorem}{Theorem}
\newtheorem{corollary}{Corollary}

\newcommand{\E}{\mathbb{E}}
\newcommand{\Var}{\operatorname{Var}}
\newcommand{\KL}{D}
\newcommand{\TV}{\mathcal{V}}
\newcommand{\bI}{\mathbf{I}}
\DeclareMathOperator{\Beta}{Beta}

\title{Covert Noise Modulation via Key-Driven Sparse Correlation Signaling and Keyless Scheme}
\renewcommand{\shorttitle}{Covert Noise Modulation}
\date{December 2026}

\author{%
  Hadi Zayyani \\
  National Institute of Telecommunications (Inatel)\\
  Santa Rita do Sapuca\'{\i}, Brazil\\
  \texttt{hadi.zayyan@posdoc.inatel.br}
  \And
  Nargess Sadeghzadeh-Nokhodberiz \\
  National Institute of Telecommunications (Inatel)\\
  Santa Rita do Sapuca\'{\i}, Brazil\\
  \texttt{nargess@posdoc.inatel.br}
  \AND
  Felipe A. P. de Figueiredo \\
  National Institute of Telecommunications (Inatel)\\
  Santa Rita do Sapuca\'{\i}, Brazil\\
  \texttt{felipe.figueiredo@inatel.br}
  \And
  Rausley A. A. de Souza \\
  National Institute of Telecommunications (Inatel)\\
  Santa Rita do Sapuca\'{\i}, Brazil\\
  \texttt{rausley@inatel.br}
}

\hypersetup{
  pdftitle={Covert Noise Modulation via Key-Driven Sparse Correlation Signaling and Keyless Scheme},
  pdfauthor={Hadi Zayyani, Nargess Sadeghzadeh-Nokhodberiz, Felipe A. P. de Figueiredo, Rausley A. A. de Souza},
  pdfkeywords={Covert communication, noise modulation, correlation detector, low probability of detection, square-root law}
}

\begin{document}

\maketitle

\begin{abstract}
Noise modulation conveys information through the statistics of a transmitted noise waveform, which makes it look like a natural fit for low-probability-of-detection communication. We show that the classical two-variance scheme is not covert: any positive average added power lets a radiometer drive the warden's error probability to zero as the block length grows. We then propose a modified scheme in which a shared secret key activates only a sparse set of slots, and the information bit is carried by the sign of the correlation between two noise branches, which the legitimate receiver detects with a correlation detector. We prove that slot activating keeps the Kullback--Leibler divergence from pure noise below a constant of our choosing, give a matching converse, and derive the exact bit error probability of the correlation detector. The scheme delivers $\Theta(\sqrt{n})$ covert bits in $n$ slots. Simulations show that, at the same covertness level, dense noise modulation delivers under 0.01 bits per block, whereas the proposed scheme delivers two to three orders of magnitude more once $n\ge10^3$. A keyless variant, in which the message replaces the key, is also covert when Bob has a modest link advantage over the warden.
\end{abstract}


\section{Introduction}
Noise-based communication replaces the deterministic carrier with a random waveform and puts the information in its statistics. The idea has a long history. Stochastic process shift keying was proposed for secure digital communication in~\cite{salberg2000}, Kish described stealth communication that exploits environmental noise~\cite{kish2005}, a passive wireless prototype based on modulated Johnson noise was built in~\cite{kapetanovic2022}, and Basar developed a comprehensive framework for wireless thermal noise modulation (TherMod), where the variance of the radiated thermal noise carries the bit~\cite{basar2023}. The noise modulation (NoiseMod) concept of~\cite{basar2024} extended this to externally generated noise waveforms: each bit selects a low or high variance for a block of Gaussian noise samples, and the receiver estimates the sample variance without channel knowledge.

The literature has grown quickly since. Optimal detection and error analysis of TherMod are given in~\cite{alshawaqfeh2024}; on-off digital noise modulation (OODN) conveys the bit by the presence or absence of noise~\cite{anjos2025}; quadrature noise modulation treats the two quadrature components independently~\cite{altun2026}; JEIH-NoiseMod carries information in the noise mean while harvesting energy~\cite{yapici2025jeih}; noise-domain NOMA serves several users through the noise mean and variance~\cite{yapici2025nd}; and ternary noise modulation adds an intentional silent state~\cite{bilgin2026}. A survey is available in~\cite{dasilva2026}. Also, spread-spectrum noise modulation~\cite{zayyani_ssnm}, and higher-order modulations, such as quadratic noise modulation with non-Gaussian distributions~\cite{zayyani_gqnm}, a 3D 8-ary scheme with Bayesian and kurtosis-based detectors~\cite{zayyani_3d8}, and a study of limitations, capacity, and energy trade-offs for ultra-low-power IoT~\cite{figueiredo2026}, are provided in the literature.

Most of this work is about reliability and rate. Covertness usually appears as a by-product: because the signal looks like noise, the link is expected to be difficult to detect~\cite{kish2005,ma2026a,bilgin2026}. Experiments support the practical interest. Ma \emph{et al.} built a covert thermal-noise link with on-off keying and energy detection~\cite{ma2026a} and later demonstrated a 220~GHz link over 7.7~km at 20~kbps~\cite{ma2026b}. On the theory side, covert communication has a precise answer for AWGN channels: at most $O(\sqrt n)$ bits can be sent reliably over $n$ channel uses while the warden's detection error stays bounded away from zero~\cite{bash2013,bloch2016,wang2016}. To our knowledge, noise modulation has not been analyzed against a hypothesis-testing warden in this sense, and covertness under explicit warden models is listed as an open direction in~\cite{bilgin2026}.

This letter addresses that gap. We first show that the classical two-variance scheme is not covert in the hypothesis-testing sense: every slot adds power above the noise floor, so a warden who averages the received energy detects the transmission with an error probability that vanishes as the block grows (Section~\ref{sec:model}). This does not contradict the experiments above, which rely on a warden with limited sensitivity or observation time; our statement is asymptotic in the number of samples the warden can collect. We then ask how NM can be made covert in the square-root-law sense. Our answer has two ingredients. First, a secret key selects a sparse random subset of slots, so that the added power seen by the warden grows only like $\sqrt{n}$ instead of $n$. Second, inside an active slot, the bit is carried by the sign of the correlation between two noise branches while both branches keep the same variance, and the legitimate receiver decodes with a correlation detector. The main results are a covertness theorem with a matching converse (Sections~\ref{sec:covert} and~\ref{sec:converse}) and an exact error probability for the correlation detector (Section~\ref{sec:ber}). Section~\ref{sec:keyless} removes the key, and Section~\ref{sec:results} compares the scheme with classical noise modulation and on-off digital noise modulation by simulation.

\section{System Model and Problem Formulation}\label{sec:model}
\subsection{Model}
Alice (A) sends bits to Bob (B) over $n$ slots of $N$ samples each, while Willie (W) decides whether A is transmitting. All links are real-valued AWGN channels (a complex baseband model follows by doubling $N$). In slot $i$ Willie observes $\mathbf{y}_i=\mathbf{x}_i+\mathbf{w}_i$, where $\mathbf{x}_i$ is Alice's signal ($\mathbf{x}_i=\mathbf{0}$ if she is silent) and $\mathbf{w}_i\sim\mathcal{N}(\mathbf{0},\sigma^2\bI)$ is noise of known power $\sigma^2$. The A--W path gain is absorbed into $\mathbf{x}_i$, and we measure Alice's signal by its \emph{relative variance} $\rho$ (received signal variance divided by $\sigma^2$). Bob's observation has the same form with noise power $\sigma_B^2$ and relative variance $\rho_B$. We take the worst case for Alice: Willie knows the signaling format and slot structure, but not the secret key shared by A and B.

Willie tests $H_0:\mathbf{y}_i=\mathbf{w}_i$ against $H_1:\mathbf{y}_i=\mathbf{x}_i+\mathbf{w}_i$, $i=1,\dots,n$, with induced laws $P_0$ and $P_1$. For any test, the total probability is $P_{FA}+P_{MD}\ge 1-\TV(P_0,P_1)$, with equality for the optimal test, and Pinsker's inequality gives $\TV\le\sqrt{\KL(P_1\|P_0)/2}$. A scheme is \emph{$\eta$-covert} if $\TV(P_0,P_1)\le\eta$, so that every detector shows an error with total probability of at least $1-\eta$.

\subsection{Classical noise modulation-not covert}\label{sec:classical}
In classical NM, the bit $b_i\in\{0,1\}$ (equiprobable) selects the variance of $N$ i.i.d.\ Gaussian samples in \emph{every} slot: $\mathbf{x}_i\sim\mathcal{N}(\mathbf{0},\rho_{b_i}\sigma^2\bI_N)$, with $0\le\rho_0<\rho_1$. Bob compares the slot energy with a threshold. Let $\bar\rho=(\rho_0+\rho_1)/2$.

\begin{proposition}\label{prop:classical}
If $\bar\rho>0$, the radiometer $T=\sigma^{-2}\sum_{i=1}^n\|\mathbf{y}_i\|^2$ achieves $P_{FA}+P_{MD}\le C/n$ for all fixed $\rho_0,\rho_1,N$, where $C$ does not depend on $n$. Hence $\TV(P_0,P_1)\ge 1-C/n\to1$, and classical NM is not $\eta$-covert for any $\eta<1$ once $n$ is large.
\end{proposition}
\begin{proof}
Under $H_0$, $T\sim\chi^2_{nN}$, so $\E T=nN$ and $\Var T=2nN$. Under $H_1$, conditioned on $b_i$ the slot energy $\sigma^{-2}\|\mathbf{y}_i\|^2$ is $(1+\rho_{b_i})\chi^2_N$. Hence $\E T=nN(1+\bar\rho)$ and, by the law of total variance, $\Var T=nv_1$ with $v_1=N[(1+\rho_0)^2+(1+\rho_1)^2]+N^2(\rho_1-\rho_0)^2/4$. Use the threshold $\tau=nN(1+\bar\rho/2)$, which sits $nN\bar\rho/2$ from both means. Chebyshev's inequality gives $P_{FA}\le 8/(nN\bar\rho^{2})$ and $P_{MD}\le 4v_1/(nN^2\bar\rho^{2})$, so $P_{FA}+P_{MD}\le C/n$ with $C=8/(N\bar\rho^2)+4v_1/(N^2\bar\rho^2)$.
\end{proof}

The proposition does not depend on how far apart $\rho_0$ and $\rho_1$ are: the average added power $\bar\rho$ is present in every slot and is detectable. Making $\bar\rho\propto(nN)^{-1/2}$ restores covertness but leaves only $O(1)$ bits in total, because the information per slot is of order $N\bar\rho^2$.

\subsection{Problem formulation}
Alice and Bob share a secret key, unknown to Willie, that is used once per block and is treated as an ideal random source. We seek a signaling scheme and parameters $(K,\rho,r,N)$ (introduced in Section~\ref{sec:scheme}) that solve the following problems:
\begin{equation}\label{eq:problem}
\max\; L\quad\text{s.t.}\quad \TV(P_0,P_1)\le\eta,\quad P_e^{B}\le\epsilon,
\end{equation}
where $L$ is the number of bits delivered to Bob, $P_e^B$ is his decoding error probability, and $\eta,\epsilon\in(0,1)$ are given. The main question is how the optimum of~\eqref{eq:problem} scales with $n$; we show that $L=\Theta(\sqrt n)$ is achievable and that the number of active slots cannot exceed order $\sqrt n$.

\section{Proposed Covert Scheme}\label{sec:scheme}
\subsection{Key-driven sparse activation}
The key generates i.i.d.\ indicators $a_i\sim\text{Bernoulli}(q)$, $q=K/n$, so $K$ is the expected number of active slots. Alice transmits only in slots with $a_i=1$ and stays silent otherwise. Bob knows the active positions; Willie does not. The message bits are scrambled with a key-derived pad, so that the bits carried in active slots look i.i.d.\ uniform to Willie.

\subsection{Correlation signaling}
In an active slot, Alice uses two transmit branches and sends $N$ pairs $(x_{1j},x_{2j})$, i.i.d.\ over $j$, with covariance equal to
\begin{equation}\label{eq:cov}
\sigma^2\rho\,\mathbf{C}_b,\qquad \mathbf{C}_b=\begin{bmatrix}1&r_b\\ r_b&1\end{bmatrix},\quad r_1=+r,\; r_0=-r,
\end{equation}
with $r\in(0,1)$. One realization is $x_{1j}=\sigma\sqrt{\rho}\,(\alpha_b u_j+\beta_b v_j)$ and $x_{2j}=\sigma\sqrt{\rho}\,(\alpha_b u_j-\beta_b v_j)$, where $u_j,v_j\sim\mathcal{N}(0,1)$ are independent, $\alpha_b=\sqrt{(1+r_b)/2}$ and $\beta_b=\sqrt{(1-r_b)/2}$. Both bits give each branch the same variance $\rho\sigma^2$. The bit lives only in the \emph{sign of the cross-correlation} $\rho r_b$, so a power detector sees the same distribution whatever the message. We assume the conservative case in which Willie also observes both branches.

\subsection{Correlation detector at Bob}
For an active slot, Bob computes the sample cross-correlation of
\begin{equation}\label{eq:T}
T_i=\sum_{j=1}^{N}y^{B}_{1j}\,y^{B}_{2j},\qquad \hat b_i=\mathbf{1}\{T_i>0\},
\end{equation}
where $y^{B}_{1j}$, and $y^{B}_{2j}$ are the receiver signals of Bob, where transmitting $x_{1j}$, and $x_{2j}$. This sign test needs neither $\sigma_B^2$ nor $\rho_B$. After unscrambling, the $K$ decisions form the output of a binary symmetric channel with crossover probability $P_e$ derived in Section~\ref{sec:ber}, and an error-correcting code across the active slots makes the delivery reliable.

\section{Performance Analysis}\label{sec:analysis}
\subsection{Covertness}\label{sec:covert}
Under $H_1$ the slots are i.i.d.: each is active with probability $q$, the unscrambled bits are uniform, and the noise is independent. Let $f_0=\mathcal{N}(\mathbf{0},\bI_{2N})$ be the normalized null density of one slot (in units of $\sigma^2$), and let $f_b$ be the density of an active slot with bit $b$, i.e.\ covariance $\bI_N\otimes(\bI_2+\rho\mathbf{C}_b)$. Then
\begin{equation}\label{eq:mixture}
f_1=(1-q)f_0+q\,g,\qquad g=\tfrac12 f_{0}^{\text{act}}+\tfrac12 f_{1}^{\text{act}},
\end{equation}
where $f_b^{\text{act}}$ denotes the active-slot density with bit $b$. We write $L_b=f_b^{\text{act}}/f_0$.

\begin{lemma}\label{lem:moment}
Let $\boldsymbol\Sigma_a=\bI+\boldsymbol\Delta_a$ and $\boldsymbol\Sigma_b=\bI+\boldsymbol\Delta_b$ be positive definite, and assume $\boldsymbol\Sigma_a^{-1}+\boldsymbol\Sigma_b^{-1}-\bI\succ0$. If $L_a,L_b$ are the likelihood ratios of $\mathcal{N}(\mathbf{0},\boldsymbol\Sigma_a)$ and $\mathcal{N}(\mathbf{0},\boldsymbol\Sigma_b)$ against $\mathcal{N}(\mathbf{0},\bI)$, then
\[
\E_0[L_aL_b]=\det(\bI-\boldsymbol\Delta_a\boldsymbol\Delta_b)^{-1/2}.
\]
\end{lemma}
\begin{proof}
Write the Gaussian densities.
$\E_0[L_aL_b]=(\det\boldsymbol\Sigma_a\det\boldsymbol\Sigma_b)^{-1/2}\int(2\pi)^{-d/2}e^{-\frac12\mathbf{y}^\top(\boldsymbol\Sigma_a^{-1}+\boldsymbol\Sigma_b^{-1}-\bI)\mathbf{y}}d\mathbf{y}
=[\det\boldsymbol\Sigma_a\det\boldsymbol\Sigma_b\det(\boldsymbol\Sigma_a^{-1}+\boldsymbol\Sigma_b^{-1}-\bI)]^{-1/2}.$
Since $\boldsymbol\Sigma_a(\boldsymbol\Sigma_a^{-1}+\boldsymbol\Sigma_b^{-1}-\bI)\boldsymbol\Sigma_b=\boldsymbol\Sigma_a+\boldsymbol\Sigma_b-\boldsymbol\Sigma_a\boldsymbol\Sigma_b=\bI-\boldsymbol\Delta_a\boldsymbol\Delta_b$, the product of determinants equals $\det(\bI-\boldsymbol\Delta_a\boldsymbol\Delta_b)$.
\end{proof}

In our setting $\boldsymbol\Delta_b=\rho\,\mathbf{C}_b\otimes\bI_N$. All $\mathbf{C}_b$ share the eigenvectors $(1,1)/\sqrt2$ and $(1,-1)/\sqrt2$ with eigenvalues $1\pm r_b$, so
\begin{equation}\label{eq:Lab}
\E_0[L_aL_b]=\big\{[1-\rho^2(1+r_a)(1+r_b)]\,[1-\rho^2(1-r_a)(1-r_b)]\big\}^{-N/2},
\end{equation}
and the condition of Lemma~\ref{lem:moment} reduces to $\rho(1+r)<1$.

\begin{lemma}\label{lem:chi}
Assume $\rho(1+r)<1$. Then $\chi^2(f_1\|f_0)=q^2c$ with
\begin{equation}\label{eq:c}
c=\tfrac12\big\{[1-\rho^2(1+r)^2][1-\rho^2(1-r)^2]\big\}^{-N/2}
+\tfrac12[1-\rho^2(1-r^2)]^{-N}-1,
\end{equation}
and $c=N\rho^2+O(\rho^4)$ uniformly in $r\in(0,1)$.
\end{lemma}
\begin{proof}
From~\eqref{eq:mixture}, $f_1/f_0-1=q(g/f_0-1)$, so $\chi^2(f_1\|f_0)=q^2\,\E_0[(\tfrac12L_0+\tfrac12L_1-1)^2]=q^2(\tfrac14\E_0[L_0^2]+\tfrac12\E_0[L_0L_1]+\tfrac14\E_0[L_1^2]-1)$, using $\E_0[L_b]=1$. Apply~\eqref{eq:Lab}: by the symmetry, $r\to-r$ the two diagonal terms are equal to the first term in~\eqref{eq:c}, and $\E_0[L_0L_1]=[1-\rho^2(1-r^2)]^{-N}$. A second-order expansion in $\rho^2$ of both terms gives $c=N\rho^2+O(\rho^4)$, with the $r$-dependence entering only at order $\rho^4$.
\end{proof}

\begin{theorem}[Covertness]\label{thm:cov}
Under the scheme of Section~\ref{sec:scheme} and $\rho(1+r)<1$, for every $n$ and $K$,
\begin{equation}\label{eq:D}
\KL(P_1\|P_0)\le n\log(1+q^2c)\le \frac{cK^2}{n},\qquad
\TV(P_0,P_1)\le K\sqrt{\frac{c}{2n}}.
\end{equation}
In particular, choosing $K=\kappa\sqrt n$ gives $\KL(P_1\|P_0)\le c\kappa^2$ and $\TV\le\kappa\sqrt{c/2}$ for all $n$, so the scheme is $\eta$-covert whenever $\kappa\le\eta\sqrt{2/c}$.
\end{theorem}
\begin{proof}
The slots are i.i.d.\ under both hypotheses, so $P_j=f_j^{\otimes n}$. For product measures, $1+\chi^2(P_1\|P_0)=(1+\chi^2(f_1\|f_0))^n$. By Jensen's inequality $\KL\le\log(1+\chi^2)$, hence $\KL(P_1\|P_0)\le n\log(1+q^2c)\le nq^2c=cK^2/n$ by Lemma~\ref{lem:chi} and $q=K/n$. Pinsker's inequality gives the bound on $\TV$.
\end{proof}

Since $c\approx N\rho^2$ for small $\rho$, the largest covert $K$ for a target $\eta$ is about $K_{\max}\approx(\eta/\rho)\sqrt{2n/N}$.

\subsection{Converse: The \texorpdfstring{$\sqrt n$}{square-root} scaling cannot be beaten}\label{sec:converse}
\begin{proposition}\label{prop:conv}
If $K=\omega(\sqrt n)$ with $\rho,r,N$ fixed, the radiometer $T=\sigma^{-2}\sum_i\|\mathbf{y}_i\|^2$ gives $P_{FA}+P_{MD}\le 36\,n/(\rho^2K^2)\to0$.
\end{proposition}
\begin{proof}
Under $H_1$ the mean of $T$ exceeds the $H_0$ mean $2nN$ by $\Delta=2N\rho K$, because an active slot has $\E\sigma^{-2}\|\mathbf{y}\|^2=2N(1+\rho)$. The variance is at most $n\,\E[(\sigma^{-2}\|\mathbf{y}_i\|^2)^2]\le16N(N+1)n$, since the largest covariance eigenvalue of an active slot is $1+\rho(1+r)<2$. Under $H_0$ the variance is $4Nn$. With the threshold at the midpoint of the means, Chebyshev's inequality gives $P_{FA}+P_{MD}\le(4Nn+16N(N+1)n)/(\Delta/2)^2=4n(4N+5)/(N\rho^2K^2)\le36n/(\rho^2K^2)$.
\end{proof}

Theorem~\ref{thm:cov} and Proposition~\ref{prop:conv} together show that $K=\Theta(\sqrt n)$ is the exact order of covert activity.

\subsection{Reliability of the correlation detector}\label{sec:ber}
\begin{theorem}[Bit error probability]\label{thm:ber}
For the detector~\eqref{eq:T} and either bit value,
\begin{equation}\label{eq:Pe}
P_e=I_{x_B}\!\left(\tfrac N2,\tfrac N2\right),\qquad x_B=\tfrac12\Big(1-\frac{\rho_B\, r}{1+\rho_B}\Big),
\end{equation}
where $I_x(a,b)$ is the regularized incomplete beta function. A rough Gaussian approximation is $P_e\approx Q\!\big(\sqrt{N+1}\,\rho_B r/(1+\rho_B)\big)$.
\end{theorem}
\begin{proof}
Normalize $\sigma_B=1$. Write $y_1y_2=[(y_1+y_2)^2-(y_1-y_2)^2]/4$. For bit $b$, $y_1+y_2$ and $y_1-y_2$ are zero-mean Gaussians with variances $2[1+\rho_B(1+r_b)]$ and $2[1+\rho_B(1-r_b)]$, and their covariance is $\Var y_1-\Var y_2=0$, so they are independent. Hence $T=\tfrac12[(1+\rho_B(1+r_b))A-(1+\rho_B(1-r_b))B]$ with $A,B\sim\chi^2_N$ i.i.d. Given $b=1$, an error ($T<0$) occurs iff $A/(A+B)<x_B$. Since $A/(A+B)\sim\Beta(N/2,N/2)$, the probability is $I_{x_B}(N/2,N/2)$; the case $b=0$ is symmetric. The Gaussian form follows from the mean $1/2$ and variance $1/[4(N+1)]$ of the beta law.
\end{proof}

\subsection{Covert throughput}
\begin{corollary}\label{cor:rate}
Take $K=\kappa\sqrt n$ with $\kappa=\eta\sqrt{2/c}$. Over the binary symmetric channel with crossover $P_e$ from~\eqref{eq:Pe}, coding across the $K$ active slots delivers
\[
L=K\big(1-h_2(P_e)\big)-o(K)=\eta\sqrt{\tfrac{2n}{c}}\,\big(1-h_2(P_e)\big)-o(\sqrt n)
\]
Bits reliably, while the scheme stays $\eta$-covert by Theorem~\ref{thm:cov}. The key consumption is about $nh_2(K/n)+K=\Theta(\sqrt n\log n)$ bits per block.
\end{corollary}

\section{Keyless Operation}\label{sec:keyless}
The key of Section~\ref{sec:scheme} only hides the active slots. Without it, Bob also does not know where the signal is, and Willie knows the codebook. We let the message itself supply the randomness.

\emph{Scheme.} A public codebook of $M=2^L$ codewords $\mathbf{x}(m)\in\{0,+,-\}^n$ is drawn once with i.i.d.\ entries, $P(0)=1-q$ and $P(+)=P(-)=q/2$, $q=K/n$. Entry $0$ means silence and $\pm$ means a correlated noise pair with $r_b=\pm r$ as in~\eqref{eq:cov}. Alice draws the message uniformly, padding it with random bits if it is shorter than $L$, and sends $\mathbf{x}(m)$. Bob decodes the support and the signs jointly by maximum likelihood over the codebook, and estimates the noise power from the $(1-q)n$ silent slots, so he needs neither pilot nor key. Willie, who knows the codebook, faces the averaged law $\bar P=M^{-1}\sum_m\prod_i f_{x_i(m)}$, where $f_0$ is the noise-only slot density and $f_\pm$ are the signed ones.

Let $c_+=\{[1-\rho^2(1+r)^2][1-\rho^2(1-r)^2]\}^{-N/2}-1$ be the constant of one signed slot, let $f_1$ be as in~\eqref{eq:mixture}, and let $\nu=\sum_xP(x)\,\chi^2(f_x\|f_1)$. For fixed $(\rho,r,N)$ and $q\to0$, $\nu=q\,c_++O(q^2)$.

\begin{theorem}[Keyless covertness]\label{thm:keyless}
Let $\rho(1+r)<1$, $K=\kappa\sqrt n$ and $\log M\ge(1+\delta)Kc_+$ (nats) for some $\delta>0$. For $n$ large, there is a public codebook with
\[
\TV(\bar P,P_0)\le\kappa\sqrt{c/2}+o(1),
\]
where $c$ is the constant of Lemma~\ref{lem:chi}. The keyless scheme is as covert as the keyed one.
\end{theorem}
\begin{proof}
Let $Q=f_1^{\otimes n}$. Over the random codebook, $\E_{\mathcal C}\bar P=Q$. Separate the transmitted codeword from the other $M-1$ and apply Jensen's inequality to the logarithm twice. This gives the soft-covering bound $\E_{\mathcal C}\KL(\bar P\|Q)\le\log(1+\E[e^{\imath}]/M)$, with $\imath$ the information density of the codeword. The slots are i.i.d., so $\E[e^{\imath}]=(1+\nu)^n\le e^{n\nu}$, and $n\nu=Kc_++O(K^2/n)$. With $\log M\ge(1+\delta)Kc_+$ the bound is at most $e^{-\delta Kc_++O(1)}\to0$. By Pinsker and Jensen, $\E_{\mathcal C}\TV(\bar P,Q)\to0$. Also $\TV(Q,P_0)\le K\sqrt{c/(2n)}$ by Theorem~\ref{thm:cov}, because $f_1$ is the same mixture. The triangle inequality, and the existence of a codebook at least as good as the average, complete the proof.
\end{proof}

\emph{Bob's side.} The message must now be long enough to randomize the support, at least $(1+\delta)Kc_+$ nats, and Bob must still decode it. By the information-spectrum (threshold) bound, any $\log M\le(1-\delta')\,nI(\mathbf{x};\mathbf{y}_B)$ is decoded with a vanishing error: the information density has the mean of order $K$ and standard deviation of order $\sqrt K$, so it concentrates. For weak signals, $nI(\mathbf{x};\mathbf{y}_B)\approx Kc_+^B/2$, where $c_+^B$ uses Bob's relative variance $\rho_B$. Both requirements hold when $\rho_B$ exceed the warden's $\rho$ by about $\sqrt2$ (1.5~dB), and by more at moderate signal levels, where $I$ falls below $\nu/2$; a Monte Carlo check at $(N,\rho,r)=(2,0.2,0.8)$ gave $I\approx0.36\,\nu$.

Keyless covertness therefore needs a link advantage for Bob, which mirrors the role of a key or an advantage in the covert-communication literature~\cite{bloch2016}. The requirement is conservative: a sharper soft-covering argument lowers it toward any positive advantage. The maximum likelihood decoder is exhaustive, and structured sparse codes with low-complexity decoding are left for future work.

\section{Numerical Results}\label{sec:results}
\begin{figure}[!t]
\centering
\includegraphics[width=0.48\textwidth]{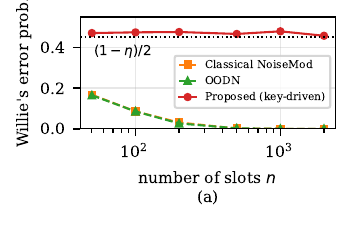}\hfill
\includegraphics[width=0.48\textwidth]{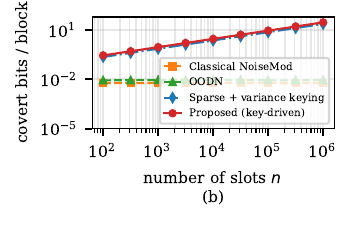}\\[6pt]
\includegraphics[width=0.48\textwidth]{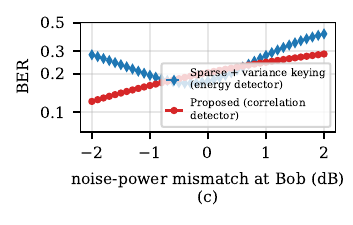}
\caption{Key-driven scheme. (a) Willie's minimum error probability (optimal test, Monte Carlo) versus $n$ at slot-level power $\bar\rho=0.1$. (b) Covert bits per block under $\TV\le0.1$, with parameters optimized per scheme. (c) Bob's BER under noise-power mismatch; positive values indicate that the actual noise power exceeds the assumed one.}
\label{fig:sim}
\end{figure}
We compare the key-driven scheme with classical NoiseMod~\cite{basar2024} (variance ratio 10) and OODN~\cite{anjos2025}, both of which use every slot, and with an ablation that keeps the sparsity but keys the bit on the variance (no correlation, energy detector). The ablation separates the effect of sparsity from that of correlation signaling. Willie runs the optimal likelihood ratio test with equal priors.

\begin{figure}[!t]
\centering
\includegraphics[width=0.49\textwidth]{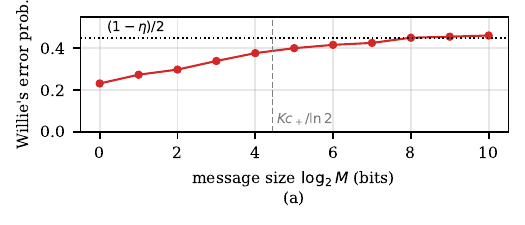}\hfill
\includegraphics[width=0.49\textwidth]{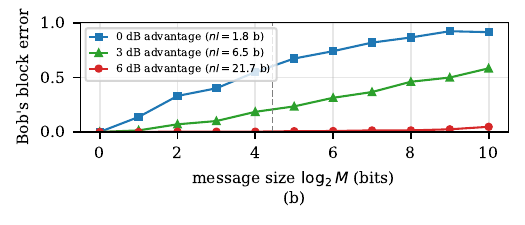}
\caption{Keyless scheme ($n=2000$, $N=8$, $\rho=0.1$, $r=0.8$, $K=21.6$). (a) Willie's minimum error probability with a public codebook versus the message size; the dashed line marks $Kc_+/\ln2$. (b) Bob's block error probability (maximum likelihood) for link advantages of $0$, $3$ and $6$~dB; $nI$ is his information per block.}
\label{fig:keyless}
\end{figure}

\emph{Setup.} In Fig.~\ref{fig:sim}(a), all schemes have slot-level power $\bar\rho=0.1$ with $2N=16$ samples per slot; the proposed scheme uses $r=0.8$ and the $K$ of Theorem~\ref{thm:cov} for $\eta=0.1$ ($3000$ trials per point). In Fig.~\ref{fig:sim}(b), every scheme is held to $\TV\le0.1$ through the same bound $\KL\le n\log(1+q^2c)\le2\eta^2$, the other parameters (up to 512 samples per slot) are optimized on a grid, and throughput is $K(1-h_2(P_e))$ with $K=n$ for dense schemes. In Fig.~\ref{fig:sim}(c), $N=16$, $\rho=0.3$ and $r=0.9$. The keyless runs (Fig.~\ref{fig:keyless}) use $n=2000$, $N=8$, $\rho=0.1$, $r=0.8$ and $K=21.6$, so $Kc_+/\ln2=4.4$ bits, with public codebooks of size $M=2^0,\dots,2^{10}$. Willie knows the codebook and runs the exact likelihood-ratio test ($4500$ trials per point); Bob runs maximum likelihood ($700$ trials) with $\rho_B=10^{\gamma/10}\rho$ for a link advantage of $\gamma$~dB.

\emph{Key-driven results.} In Fig.~\ref{fig:sim}(a), Willie's error under classical NoiseMod and OODN falls from about $0.17$ at $n=50$ to essentially zero by $n=1000$, as Proposition~\ref{prop:classical} predicts. Under the proposed scheme, it stays between $0.457$ and $0.479$, above the guaranteed $(1-\eta)/2=0.45$ up to Monte Carlo error. In Fig.~\ref{fig:sim}(b), the dense schemes deliver less than $0.01$ covert bits per block at every-$n$, because of the constraint forces $\bar\rho\propto n^{-1/2}$. The two sparse schemes grow like $\sqrt n$. At $n=10^4$ the proposed scheme delivers $2.8$ bits, about $470$ and $310$ times the classical and on-off schemes, and at $n=10^6$ it delivers $28$ bits; it also delivers about $25\%$ more than sparse variance keying at every $n$. Most of the gain over the literature therefore comes from sparsity. Correlation signaling adds a smaller constant-factor gain and the benefit in Fig.~\ref{fig:sim}(c): with exact knowledge of the noise power, the energy detector is better (BER $0.175$ versus $0.204$), but only within about $\pm0.7$~dB. At $\pm2$~dB the BER is $0.281$ and $0.410$ for the energy detector against $0.122$ and $0.285$ for the correlation detector, which needs no noise-power estimate.

\emph{Keyless results.} In Fig.~\ref{fig:keyless}(a), a tiny codebook lets Willie recognize the pattern: with $M=1$ his error is $0.23$. It rises with the message size and reaches the guaranteed $0.45$ at about $8$ bits ($1.8$ times $Kc_+/\ln2$) and $0.46$ at $10$ bits, close to the key-driven value $0.457$ at this $n$. This agrees with Theorem~\ref{thm:keyless}: the keyless scheme is as covert as the keyed one once the message is long enough to randomize the support. In Fig.~\ref{fig:keyless}(b), Bob's block error depends on the link advantage. With equal links, his information per block is only $1.8$ bits, so the covertness requirement cannot be met. At $3$~dB it is $6.5$ bits, below the roughly $8$ bits needed, and the block error at $8$ bits is $0.46$. At $6$~dB it is $21.7$ bits, and the block error stays at or below $0.05$ up to $10$ bits, so both requirements hold at once. The key-driven scheme with the same Bob carries $K(1-h_2(P_e))=0.39$, $1.29$ and $3.63$ bits at $0$, $3$ and $6$~dB.

\begin{table}[!t]
\caption{Key-driven versus keyless operation}
\label{tab:procon}
\centering\small
\begin{tabular}{@{}l>{\raggedright\arraybackslash}p{2.5in}>{\raggedright\arraybackslash}p{2.7in}@{}}
\toprule
 & Key-driven & Keyless \\
\midrule
Secret & About $K\log_2(n/K)$ key bits per block & None; the message is the randomness \\
Link & Works with equal links & Needs Bob's advantage over Willie (1.5~dB in the bound, 6~dB in Fig.~\ref{fig:keyless}) \\
Covertness & Any message, $K\le\kappa\sqrt n$ (Thm.~\ref{thm:cov}) & Needs $\log M\ge(1+\delta)Kc_+$, so short messages are padded (Thm.~\ref{thm:keyless}) \\
Payload & $K(1-h_2(P_e))$ bits from hard sign decisions & Up to $nI(\mathbf{x};\mathbf{y}_B)$, which includes position information \\
Decoder & Sign test on $K$ known slots, $O(nN)$ & Maximum likelihood over $2^L$ codewords \\
Risk & A leaked or desynchronized key breaks covertness and decoding & No key to lose; success depends on the assumed advantage \\
\bottomrule
\end{tabular}
\end{table}

\emph{Key-driven versus keyless.} Table~\ref{tab:procon} summarizes the trade-off. The key-driven scheme works with equal links and any message length, but needs a pre-shared secret and carries only the sign bits. The keyless scheme needs no key and, with a strong enough Bob, carries more bits, since the positions of the active slots become information: $10$ bits at block error at most $0.05$ and $6$~dB, against $3.6$ bits. Its price is the link advantage, minimum message length, and exhaustive decoder.

\section{Conclusion}
We showed that classical two-variance noise modulation is detectable by a radiometer with a vanishing error and proposed a key-driven sparse scheme that carries the bit in the correlation between two equal-power noise branches. The scheme is $\eta$-covert with $K=\Theta(\sqrt n)$ active slots, the order is tight, and Bob's correlation detector has an exact closed-form error probability, giving $\Theta(\sqrt n)$ covert bits. A keyless variant, in which the message supplies the randomness, keeps the same covertness when Bob has a link advantage over Willie. Natural extensions are unknown noise power at Willie, fading links, and finite-blocklength coding across the active slots.

\section*{Acknowledgments}
This work was partially funded by CNPq (Grant Nos. 302085/2025-4 and 306199/2025-4), by Minas Gerais Research Foundation (FAPEMIG) (Grant Nos. PPE-00124-23, APQ-04523-23, RED-00194-23, and APQ-05305-23), by the Brasil 6G project (1245.010604/2020-14), supported by RNP and MCTI, and by the project XGM-AFCCT-2026-8-27-1, supported by xGMobile -- EMBRAPII-Inatel Competence Center on 5G and 6G Networks, with financial resources from the PPI IoT/Manufatura 4.0 from MCTI grant number 052/2023, signed with EMBRAPII, by Centro de Compet\^{e}ncia em Redes 5G e 6G Ref. Finep n\textordmasculine{} 1060/2 contract n\textordmasculine{} 0-1-25-0883-00. We acknowledge the support of ABRINT, MODIRUM | GESPI, NIC.br, Ericsson Brasil, and Volkswagen Truck \& Bus.

\end{document}